\documentclass{iau}
\usepackage{amsmath}
\usepackage{graphicx}
\usepackage{multirow}

\begin{document}

\lefttitle{Aryan et al. 2026}
\righttitle{Evolutionary dynamics of the favoured 11 M$_{\odot}$ progenitor model of SN~2024ggi}

\jnlPage{1}{7}
\jnlDoiYr{2026}
\doival{10.1017/xxxxx}

\aopheadtitle{Proceedings IAU Symposium}
\editors{The editors}

\title{Evolutionary dynamics of the favoured 11 M$_{\odot}$ progenitor model of SN~2024ggi from 1D stellar evolutArXiion simulations}

\author{ Amar~Aryan}
\affiliation{$^{1}$Graduate Institute of Astronomy, National Central University, 300 Jhongda Road, 32001 Jhongli, Taiwan
\email{amar@astro.ncu.edu.tw, amararyan941@gmail.com}}

\begin{abstract}
This proceeding presents the details on the evolutionary dynamics of the favoured 11\,M$_{\odot}$ model for SN 2024ggi from Aryan et al. 2025. The analysis encompasses the comprehensive life history of the progenitor star, tracking key physical parameters across distinct evolutionary phases, including the evolution of surface rotation, mass-loss rate, core-density vs core-temperature curve, ongoing physical processes and the mass fractions at different evolutionary stages. Finally, the synthetic multi-band light curves derived from the radiative hydrodynamic simulations are compared with the observed light curves of SN~2024ggi, demonstrating satisfactory agreement.

\end{abstract}


\maketitle

\section{Introduction}

SN~2024ggi is among the nearest core-collapse supernovae (CCSNe) of this decade. It was caught very early; only about 6\,hr post the explosion \citep[][]{2025ApJ...983...86C}. The early spectroscopy detected flash ionisation features indicating the presence of dense circumstellar material (CSM) around the exploding progenitor \citep[][]{2024ApJ...972..177J, 2024A&A...688L..28P,2024ApJ...972L..15S, 2024ApJ...970L..18Z, 2025ApJ...983...86C}. The optical spectroscopic observations put a constraints of 10$^{-6}$ - 10$^{-2}$\,M$_{\odot}$\,yr$^{-1}$ \citep[][]{2024ApJ...972..177J,2024ApJ...969L..15X,2024ApJ...972L..15S, 2024ApJ...970L..18Z} on the mass-loss rate to form the CSM; however, the early-time millimeter observations suggested a mass-loss rate of $\sim$5$\times$10$^{-5}$\,M$_{\odot}$\,yr$^{-1}$ for the eruptive model \citep[][]{2025ApJ...978L..27H}.

Owing to its proximity and apparently bright nature, SN~2024ggi provided researchers with the opportunity to probe deeper into the nature of the progenitor, the surrounding CSM, and the late evolutionary stages of massive stars. The pre-explosion detection of the progenitor put a constraint of 10 - 17\,M$_{\odot}$ on the zero-age main-sequence (ZAMS) mass \citep[][]{2024ApJ...969L..15X, 2024ApJ...971L...2C, 2024ApJ...977L..50H}. Detailed nebular phase near- and mid-infrared studies indicate negligible microscopic mixing \citep[][]{2025A&A...704L...6D}, dust formation in the ejecta \citep[][]{2026ApJ..1000...80H, 2026ApJ...997..330M}, chemical inhomogeneity, and aspherical ionisation of inner ejecta \citep[][]{2026ApJ..1006...66J}. SN~2024ggi (along with SN~2024ixf) also provided a good opportunity to study the effects of pulsations on the structures of massive stars before explosion. The study by \citet[][]{2026ApJ...998L..40L} found insufficient evidence for the claimed pulsation period of the progenitor of SN~2024ggi and speculated it to be a binary merger product.      

\begin{figure*}	
    \includegraphics[width=0.525\columnwidth]{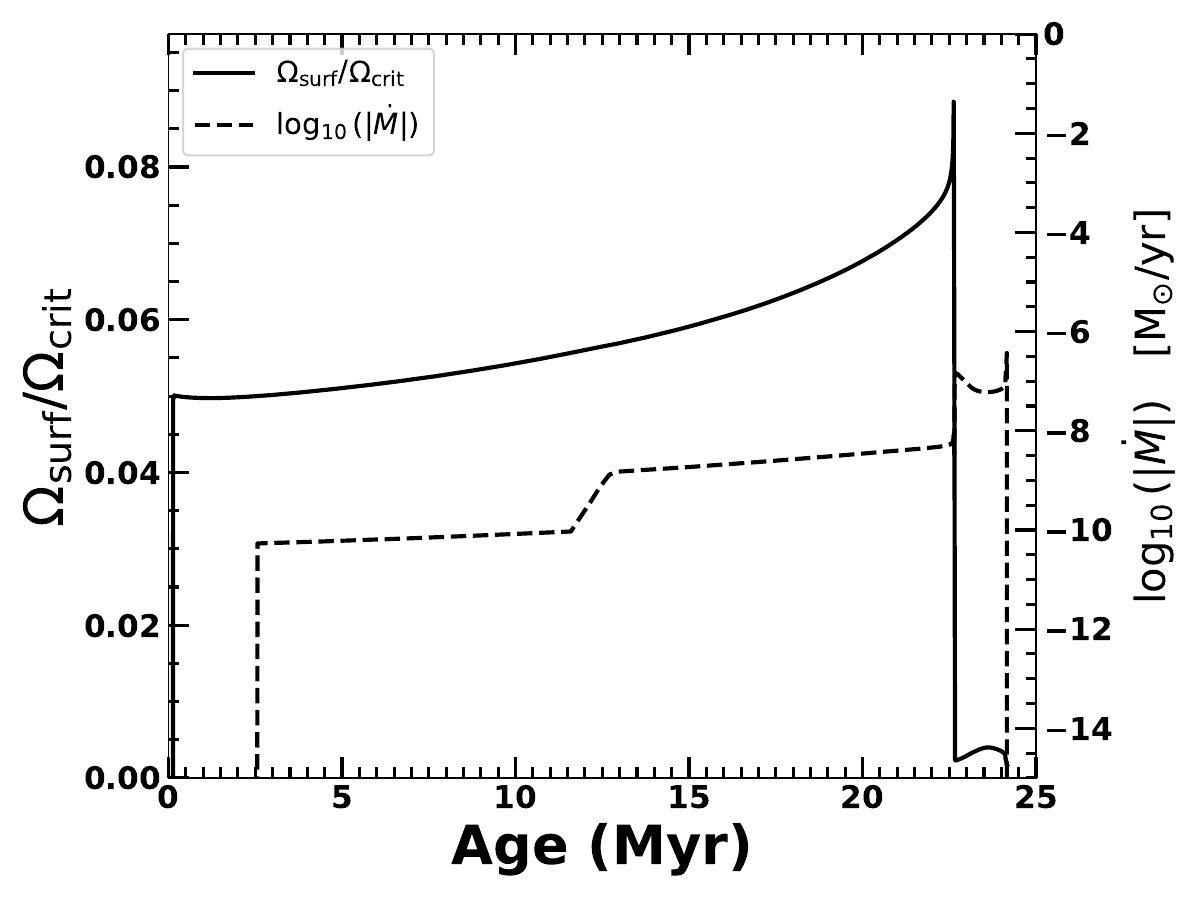}
    \includegraphics[width=0.49\columnwidth]{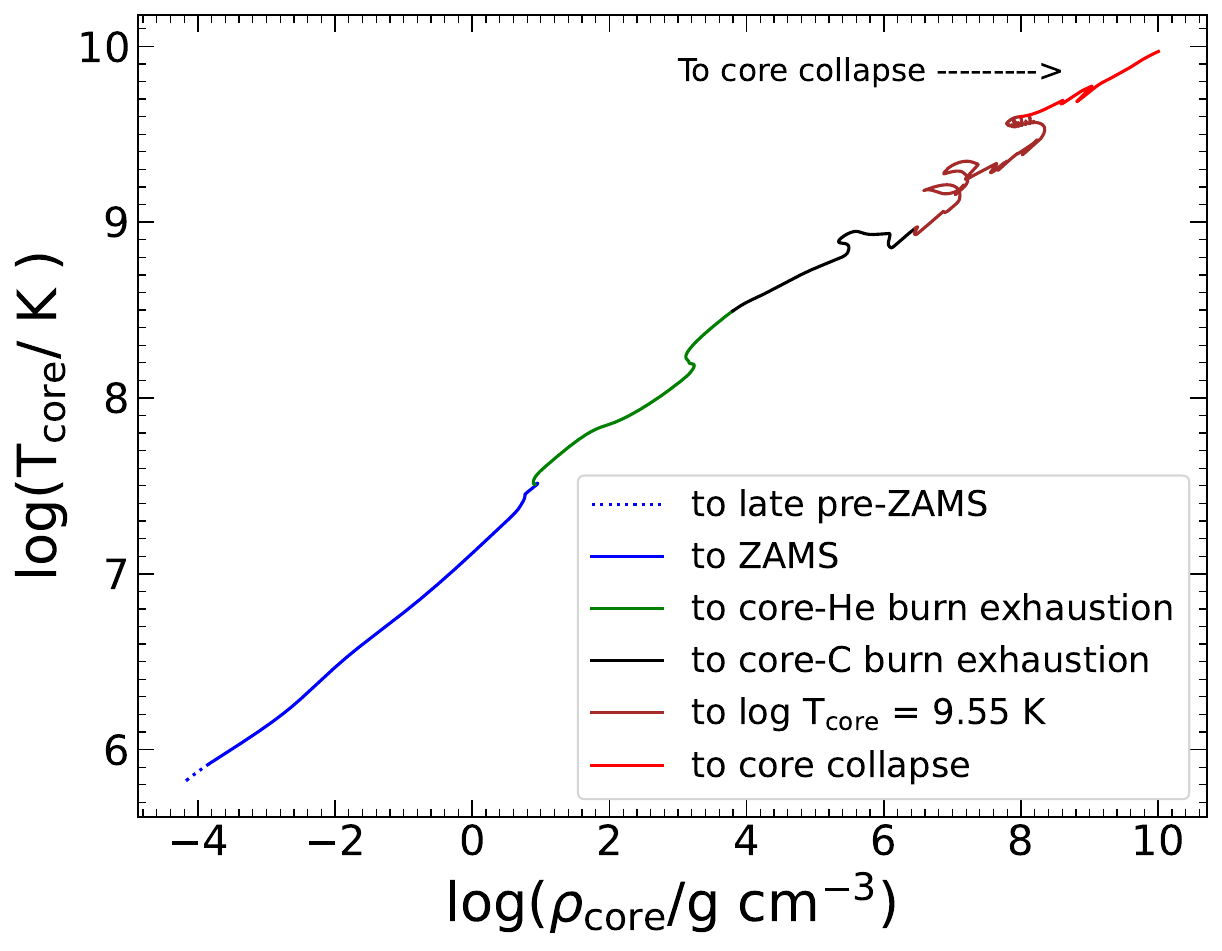}
    \caption{Left: The evolution of the surface rotation and the variation of the mass-loss rate as the progenitor evolves from the pre-ZAMS to the onset of the core-collapse stage. Right: The variation of core-density and core-temperature as the model passes through various stages of stellar evolution.}
    \label{fig:omega_n_mdot_Rho_n_T}
\end{figure*}

Based on the [O~{\tt I}] luminosity in nebular spectroscopy of SN~2024ggi, \citet[][]{2025A&A...703A..12F} estimate M$_{ZAMS}$ = 12 - 15\,M$_{\odot}$, while \citet[][]{2026ApJ..1000...80H} find M$_{ZAMS}$\,$\approx$\,14\,M$_{\odot}$. In line with these mass estimates, \citet[][]{2025A&A...699A..60E} utilised a grid of progenitor models to reproduce the observed bolometric light curve
and velocity evolution of SN 2024ggi, constraining a 15\,M$_{\odot}$ ZAMS progenitor for SN~2024ggi. Later, detailed stellar evolution simulation and radiative hydrodynamic modelling by \citet[][]{2025ApJ...994..266A} provide a constraint of 11$^{+1}_{-1}$\,M$_{\odot}$ progenitor. This progenitor with a ZAMS  mass of 11$^{+1}_{-1}$\,M$_{\odot}$ not only matched the position of
the pre-explosion detected progenitor candidate on the HR-diagram, but also explained the observed bolometric light curve and velocity evolution satisfactorily.

This proceeding presents details on the favoured 11\,M$_{\odot}$ progenitor from \citet[][]{2025ApJ...994..266A} and also includes multi-band light curve comparison of the synthetic light curves resulting from the explosion of this model with actual SN~2024ggi photometry. Throughout the paper, a redshift-independent host-galaxy distance of 7.24$\pm$0.20\,Mpc \citep[][]{2006ApJS..165..108S} and a total extinction of E(B-V)$_{\rm host+MW}$= 0.154 mag \citep[][]{2025ApJ...983...86C} are adopted.
\begin{figure*}[ht!]
    \includegraphics[height=5cm,width=0.49\textwidth,angle=0]{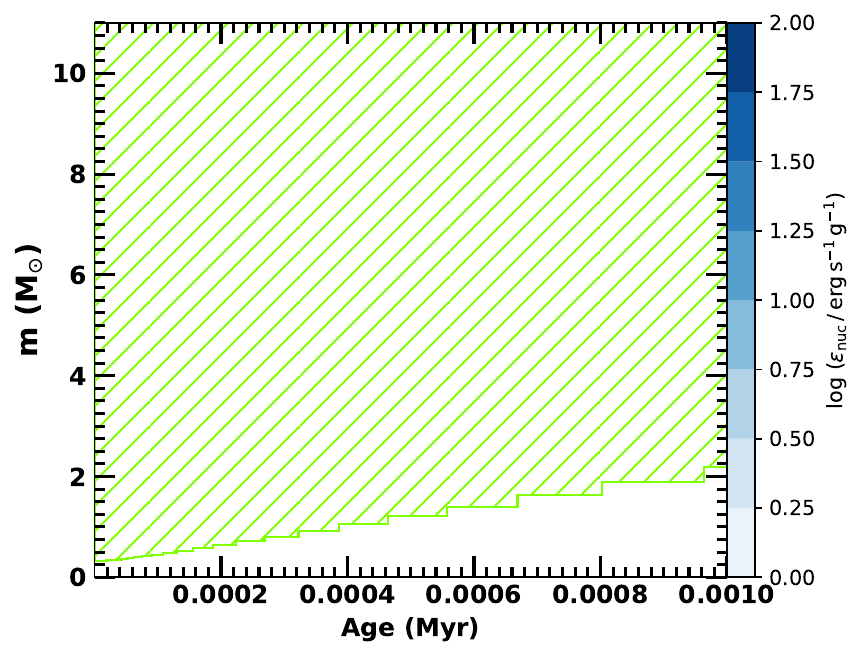}
    \includegraphics[height=5cm,width=0.49\textwidth,angle=0]{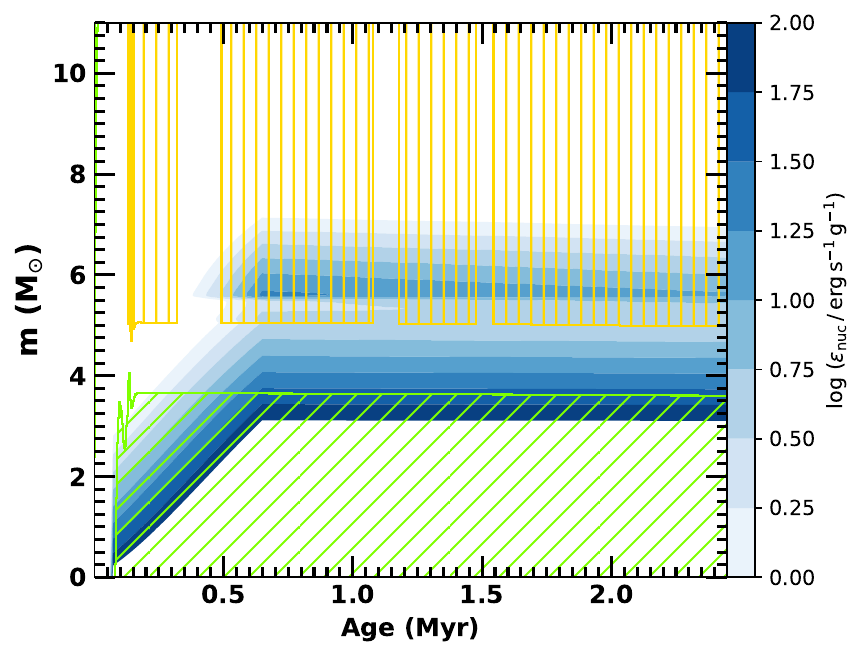}\\
    \includegraphics[height=5cm,width=0.49\textwidth,angle=0]{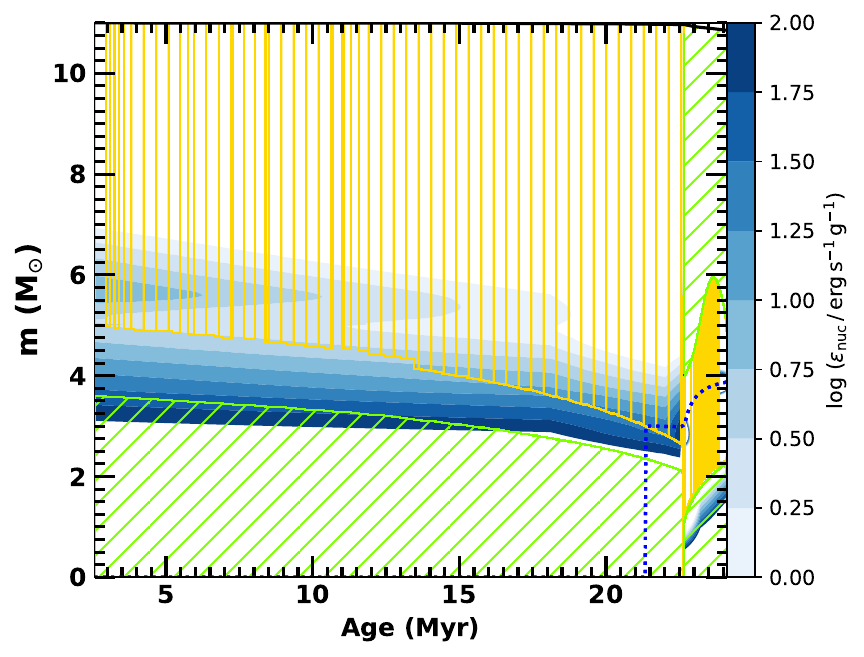}
    \includegraphics[height=5cm,width=0.49\textwidth,angle=0]{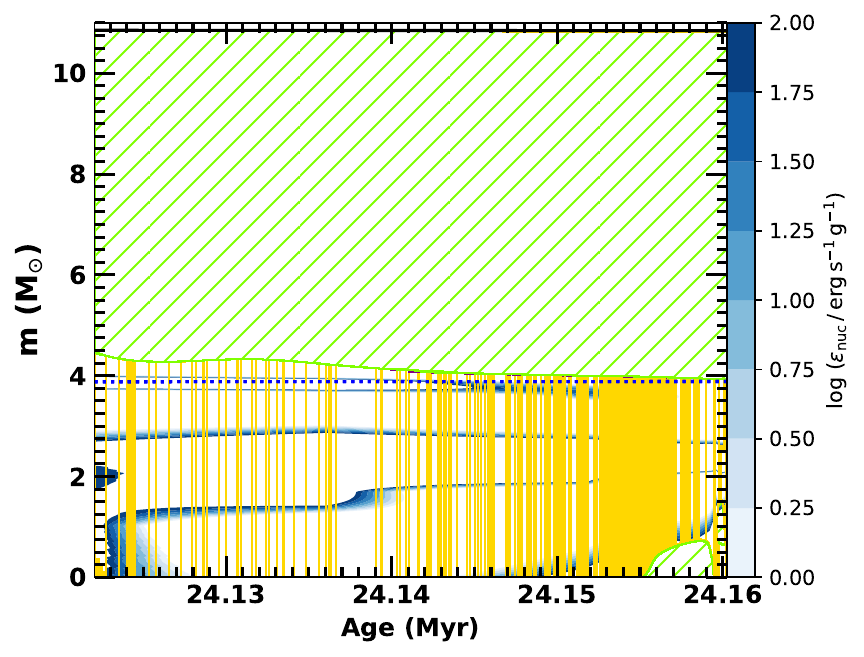}\\
    \includegraphics[height=5cm,width=0.49\textwidth,angle=0]{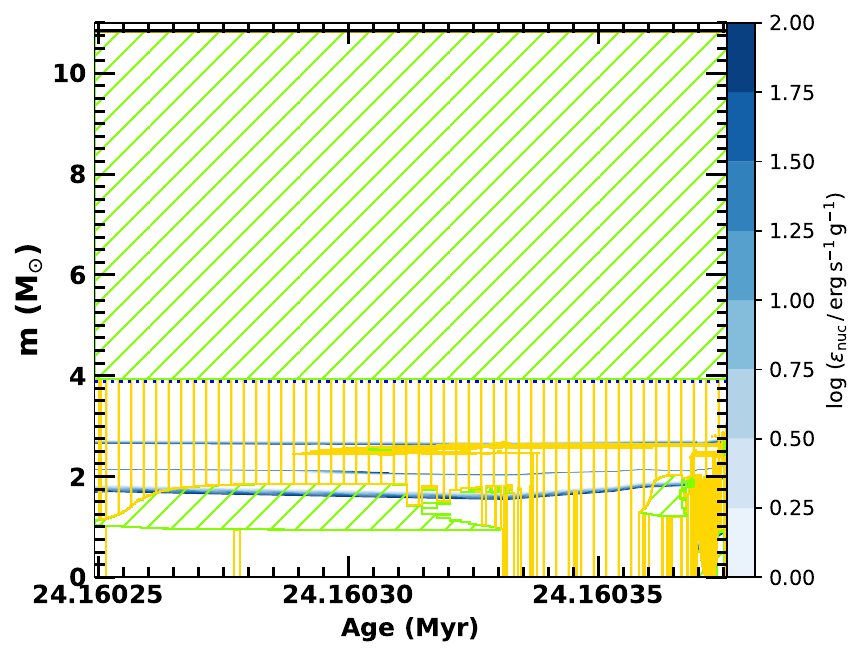}
    \includegraphics[height=5cm,width=0.49\textwidth,angle=0]{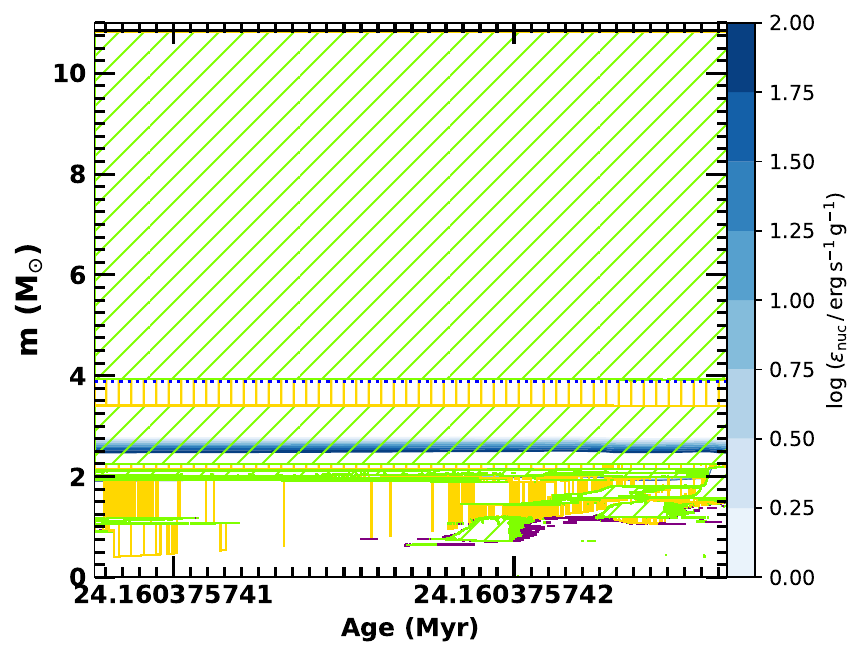}
   \caption {The Kippenhahn diagrams indicating the internal structures and mixing histories as the progenitor evolves through different phases. The top left-hand panel indicates the Kippenhahn diagram for the evolution to reach late pre-ZAMS stage and the top right-hand panel indicates the Kippenhahn diagram for the evolution from the late pre-ZAMS to ZAMS stage. The middle left-hand panel indicate the evolutionary stage from ZAMS to the exhaustion of core-helium burning, while the middle right-hand panel indicate the evolutionary stage from core-helium exhaustion to core-carbon exhaustion. The bottom left-hand panel indicates the evolution from core-carbon exhaustion to the stage when the core temperature reaches log T$_{\rm core}$ = 9.55\,K. Finally, the bottom right-hand panel shows the onward evolutionary stage till the onset of core collapse. Green hatching $\equiv$ Convective region and yellow region $\equiv$ thermohaline mixing. The blue dotted lines mark the helium core boundary.} 
    \label{fig:kippenhahn}
\end{figure*}

\section{Evolutionary Dynamics}
The 1D-stellar evolution of the favoured 11\,M$_{\odot}$ model was performed using the modules for experiments in stellar astrophysics  {\tt MESA}, version r24.03.1 \citep[][]{2011ApJS..192....3P, 2013ApJS..208....4P, 2015ApJS..220...15P, 2018ApJS..234...34P, 2019ApJS..243...10P, 2023ApJS..265...15J}. The finer details of the {\tt MESA} setups are already published in \citet[][]{2025ApJ...994..266A}. The next few subsections present a discussion of the physical and internal structures, ongoing processes, and the distribution of different elemental species within stellar interiors.   

\subsection{Rotation and Mass-loss rate}
The left-hand panel of Fig.~\ref{fig:omega_n_mdot_Rho_n_T} shows the variation of the surface angular velocity ($\Omega_{\rm surf}$) and corresponding mass-loss rate as the model passes through various stages of evolution starting from pre-ZAMS up to the onset of the core-collapse stage. The model arrives on the ZAMS with the specified small angular velocity of 0.05\,$\Omega_{\rm crit}$. Here, $\Omega_{\rm crit}$ is the critical angular velocity given as in \citet[][]{2013ApJS..208....4P} by $\Omega_{\rm crit}^2 = (1-L/L_{\rm edd})GM/R^3$, where $L_{\rm edd}$ is the Eddington luminosity. As the model evolves through the main sequence and various stages of nuclear burning, the surface angular velocity gradually increases and peaks sharply around 23.5 Myr. The mass-loss rate remains below 10$^{-8}$\,M$_{\odot}$\,yr$^{-1}$ for the major part of the evolutionary stages; however, it exceeds 10$^{-7}$\,M$_{\odot}$\,yr$^{-1}$ for the final stages beyond 23.5 Myr. Owing to such small mass-loss rates, the model had lost only a small amount of mass at the pre-SN stage.

\subsection{Core-density vs core-temperature}
The right-hand panel of Fig.~\ref{fig:omega_n_mdot_Rho_n_T} shows the evolution of the core-density ($\rho_{\rm core}$) vs core-temperature (T$_{\rm core}$) curve as the model evolves through various stages. The evolution of the model is segmented in different phases in {\tt MESA}. It evolves for $\sim$ 1000\,yr marking the evolution up to late pre-ZAMS (dotted-blue line) and then arrives on the ZAMS (solid-blue line) with specified rotation. The arrival on the ZAMS is marked when the ``hydrogen" mass fraction in the core reaches 0.68 (marked by the control {\tt xa\_central\_lower\_limit(1) = 0.68d0} in the corresponding inlist file). The next segment (green) marks the evolution from ZAMS upto the stage of the exhaustion of the core-helium burning, which is marked when the ``helium" mass fraction in the core reaches $1\times10^{-6}$. In the next part of the evolution (solid-black line), the model evolves upto the stage of the exhaustion of core-carbon marked by the ``carbon" mass fraction in the core reaching $1\times10^{-3}$. From the exhaustion of the core-carbon burning stage, the model continues to evolve further (solid-brown line) by passing through subsequent episodes of heavier metals (oxygen, neon, etc.) burning and arrives at the phase when the log T$_{\rm core}$ is 9.55\,K, thus setting the stage for silicon burning. Once the silicon burning in the core starts, the model begins to develop an inert iron core (red-solid line). One can see that during the last evolutionary stages, the $\rho_{\rm core}$ and T$_{\rm core}$ reach in excess of $10^{10}$\,g\,cm$^{-3}$ and $10^{10}$\,K; a condition suitable for the core to start collapsing. The onset of core collapse is marked when the infall velocity of any region inside the iron core exceeds the specified infall velocity limit of 1000\,km\,s$^{-1}$ (set by the control {\tt fe\_core\_infall\_limit = 1d8} in the corresponding inlist file).

\subsection{Internal Structure and Mixing History}
While discussing the evolution of the $\rho_{\rm core}$ vs T$_{\rm core}$ curve across various stages, the criteria that mark the termination of each stage were also highlighted. Those criteria are the default setups from {\tt MESA} adopted based on the results of current progress in the massive star evolution theories. Following the overview of physical properties such as rotation, mass loss, core temperature, and density, the subsequent section addresses the internal mechanisms driving stellar evolution. The subplots of Fig.~\ref{fig:kippenhahn} represent the Kippenhahn diagrams corresponding to various evolutionary stages.  In these subplots, the green hatchings indicate the convective regions, and the dark yellow regions mark the stellar interiors where the thermohaline mixing is going on. Also, the logarithm of the specific nuclear energy generation rate ($\epsilon_{nuc}$) inside the stellar interiors is indicated by the blue colour gradients. The model starts as a convective blob of gas in the pre-ZAMS stage, as indicated by the top left-hand panel. It then slowly ignites hydrogen burning in the core and reaches the ZAMS (top right-hand panel). One can see that during the evolution from pre-ZAMS to ZAMS, the core becomes convective and the thermohaline mixing starts to occur in the outer region. The middle left-hand panel indicate the evolution of the model from ZAMS upto the core-helium depletion stage. For most of the evolution (the main sequence) in this stage, the core continues to stay convective, and the outer region stays thermohaline mixing dominated; however, one can see the thermohaline mixing region being sandwiched between the core and outer convective regions once the helium burning in the core starts. The middle right-hand panel shows the onward evolution of the model from the previous stage up to the core-carbon depletion stage. During this stage, the core becomes thermohaline mixing dominated, and the outer region becomes convective. The bottom left-hand panel depicts the evolutionary stage after core-carbon depletion to a stage where log T$_{\rm core}$ approaches 9.55\,K, thus facilitating the stage for silicon burning. The bottom right-hand panel indicates the very short silicon burning stage responsible for the formation of an inert iron core. During these late evolutionary stages (bottom-panel subplots), the outer region remains convective and complex mixing occurs within the core.      

\subsection{Mass Fraction Profiles at Various Epochs}
\begin{figure*}
    \includegraphics[height=5cm,width=0.45\textwidth,angle=0]{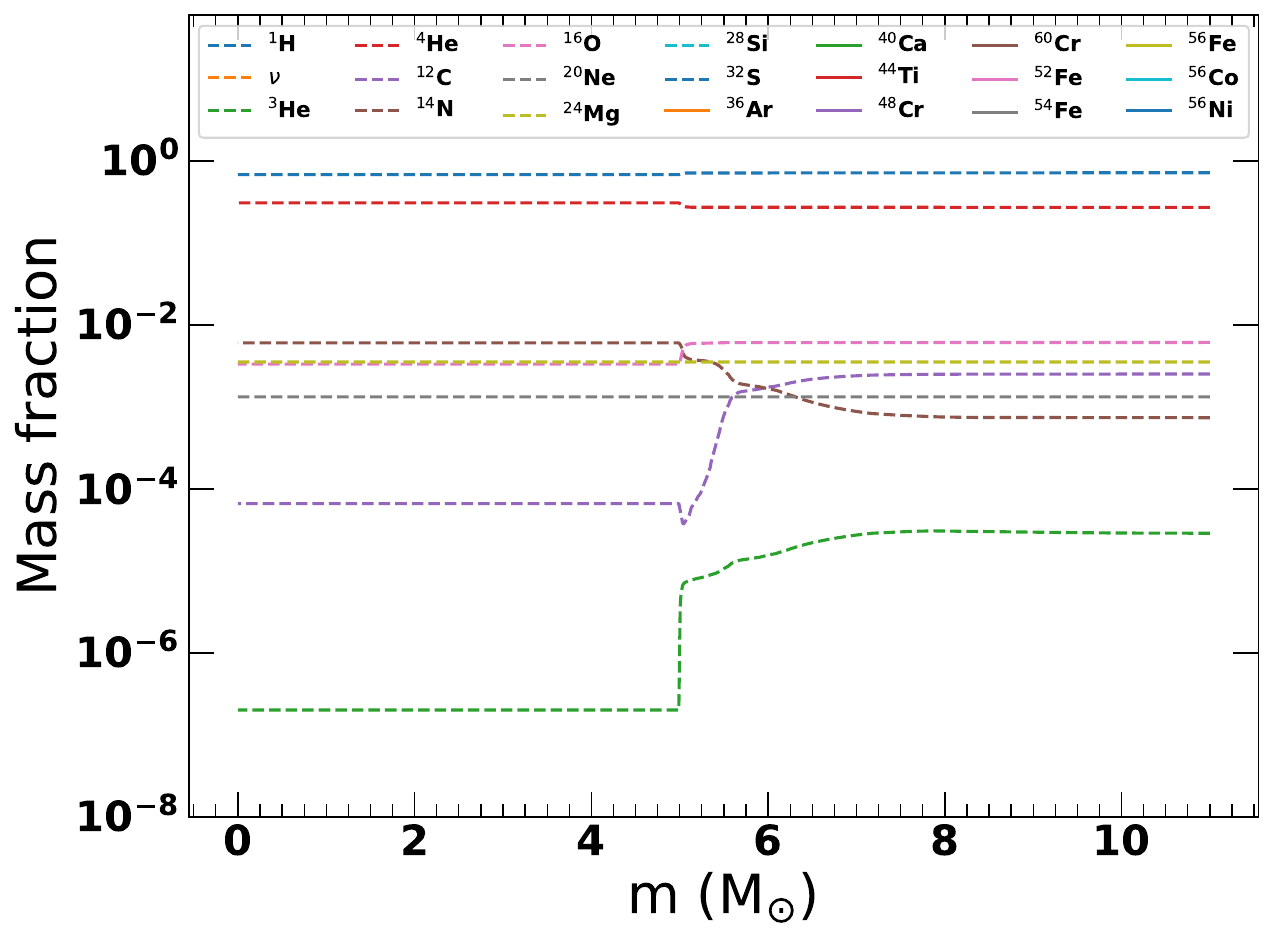}
    \includegraphics[height=5cm,width=0.45\textwidth,angle=0]{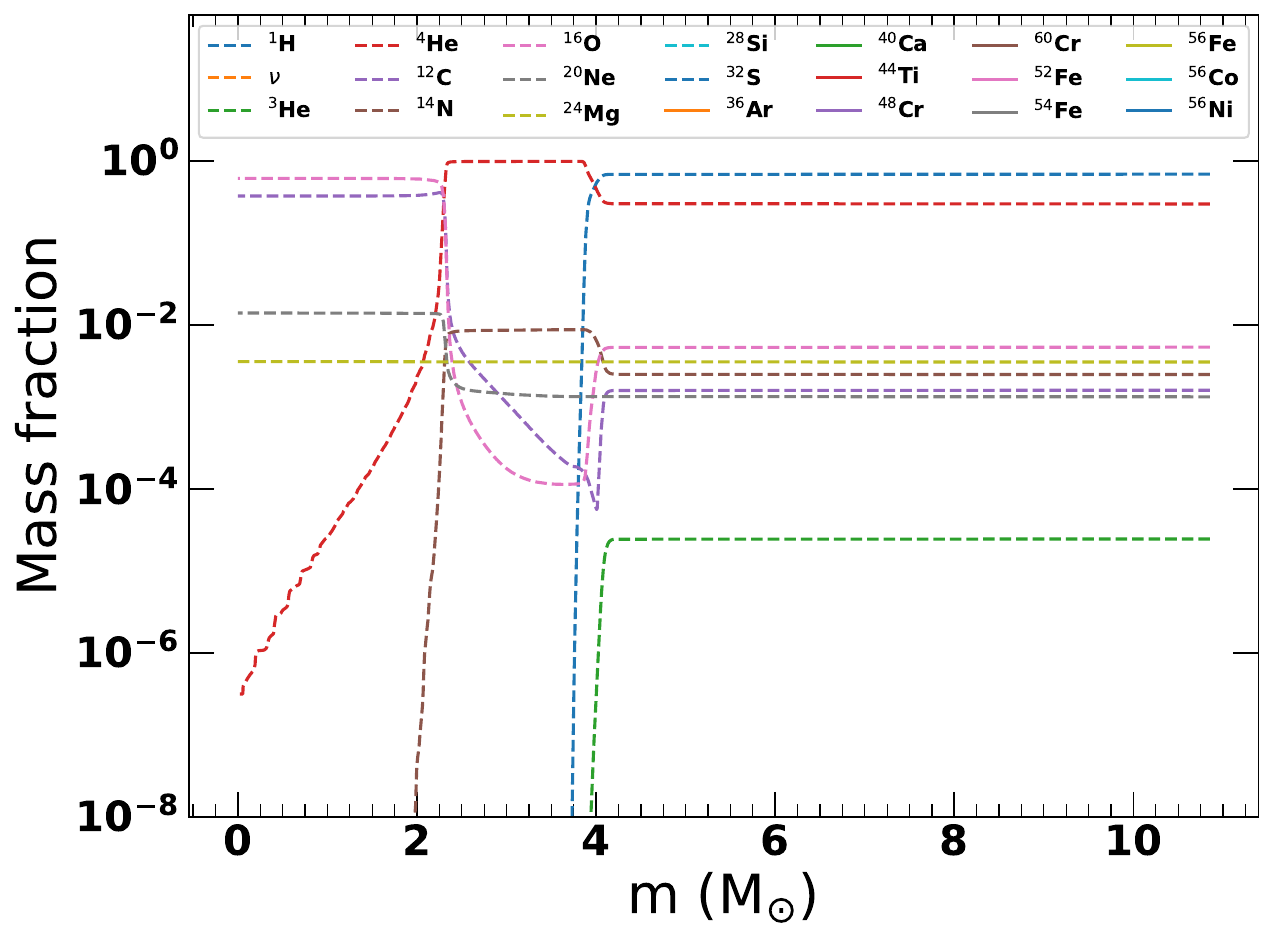}\\
    \includegraphics[height=5cm,width=0.45\textwidth,angle=0]{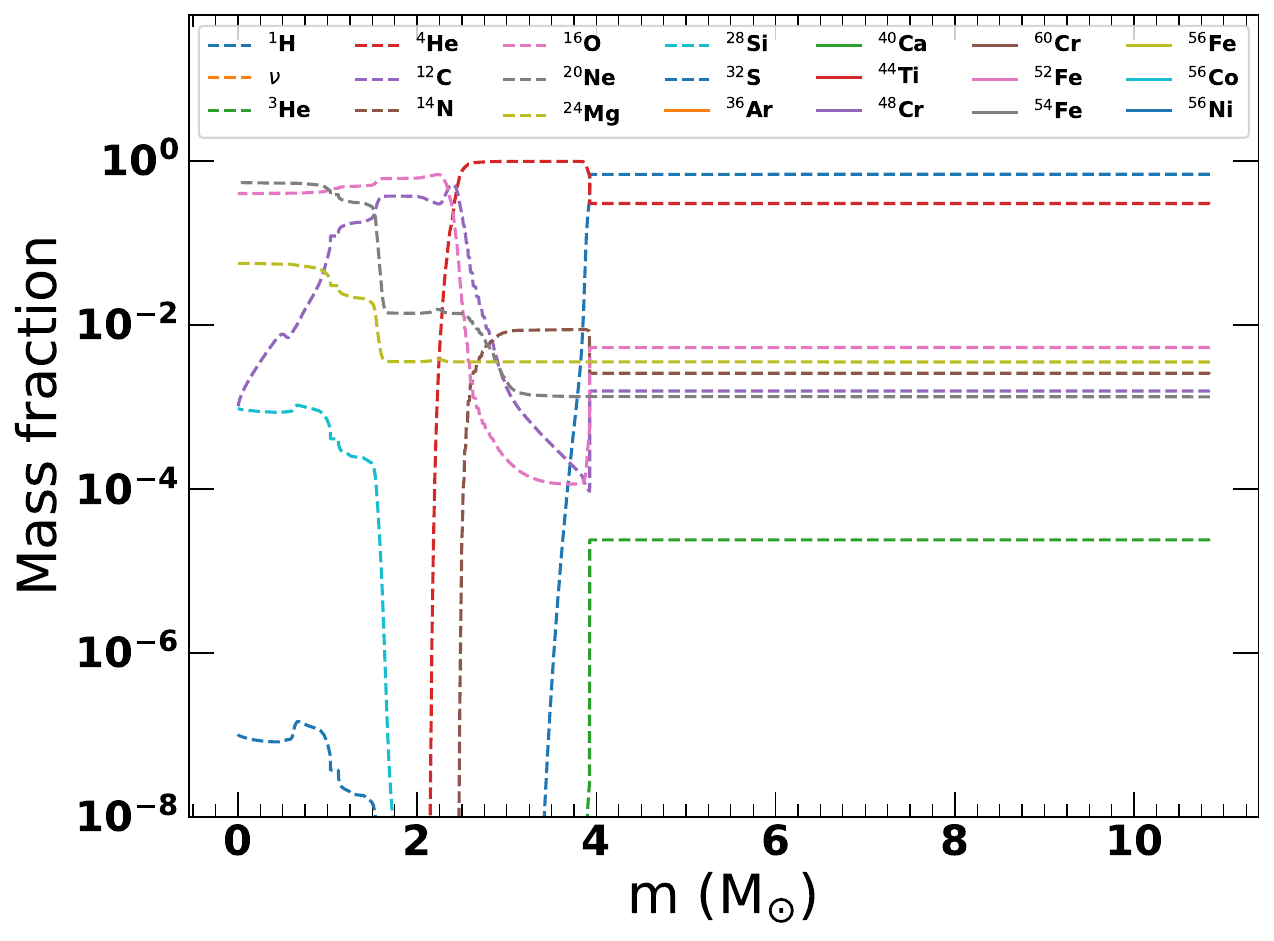}
    \includegraphics[height=5cm,width=0.45\textwidth,angle=0]{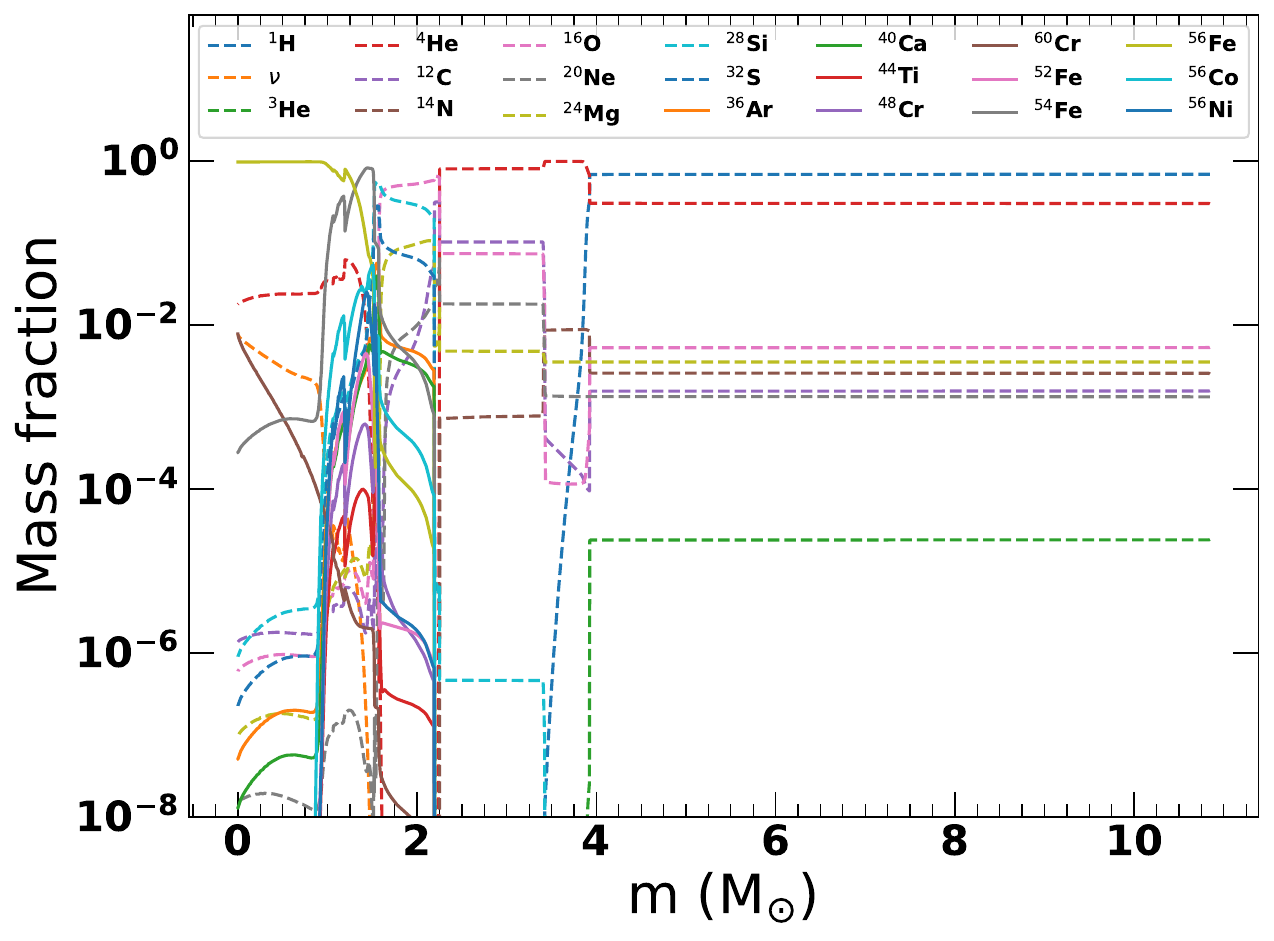}
   \caption {The mass fractions (in logarithmic scale) of different species at different evolutionary epochs. The top left-hand panel indicates the ZAMS stage, while the top right-hand panel shows the exhaustion of the core-helium burning stage. The bottom left-hand and right-hand panels indicate the stage of core-carbon burning exhaustion and the onset of the core-collapse stage, respectively.}
    \label{fig:mass_fraction}
\end{figure*}

This section discusses the mass fractions of various species after the termination of important evolutionary stages. The top left-hand panel of Fig.~\ref{fig:mass_fraction} indicates the termination of the pre-main-sequence stage and the arrival of the model on the ZAMS. As expected, the model is primarily dominated by a significant fraction of hydrogen and helium. Owing to the assumed solar metallicity of Z=0.0142, one can see corresponding small fractions of metals heavier than helium. The top right-hand panel shows the exhaustion of the core-helium burning stage. It is evident that the helium fraction in the core has fallen below 10$^{-6}$ (the stopping condition as discussed in the above subsections) and the core is dominated by a significant fraction of carbon and oxygen. The outer layers are primarily composed of hydrogen and helium. The bottom left-hand panel shows the exhaustion of the core-carbon burning stage. It is evident that the mass fraction of the carbon in the core has gone below 10$^{-3}$ (the stopping condition as discussed in the above subsections). The tiny decline in oxygen mass fraction in the core and the increase in neon mass fraction in the core mark the oxygen burning. Finally, the bottom right-hand panel indicates the onset of the core-collapse stage. It can be noticed that at the end of the evolutionary stage marked by the onset of core collapse, the model has developed an inert iron ($^{56}$Fe) core. Another good evidence of the arrival of the core collapse stage is provided by the significant fraction of neutrinos ($\nu$) which were absent in the earlier stages. The model has lost only a small amount of mass, thus the outer envelope is still dominated by hydrogen; a key characteristic of hydrogen-rich CCSNe.  

\begin{figure}	
    \includegraphics[width=\columnwidth]{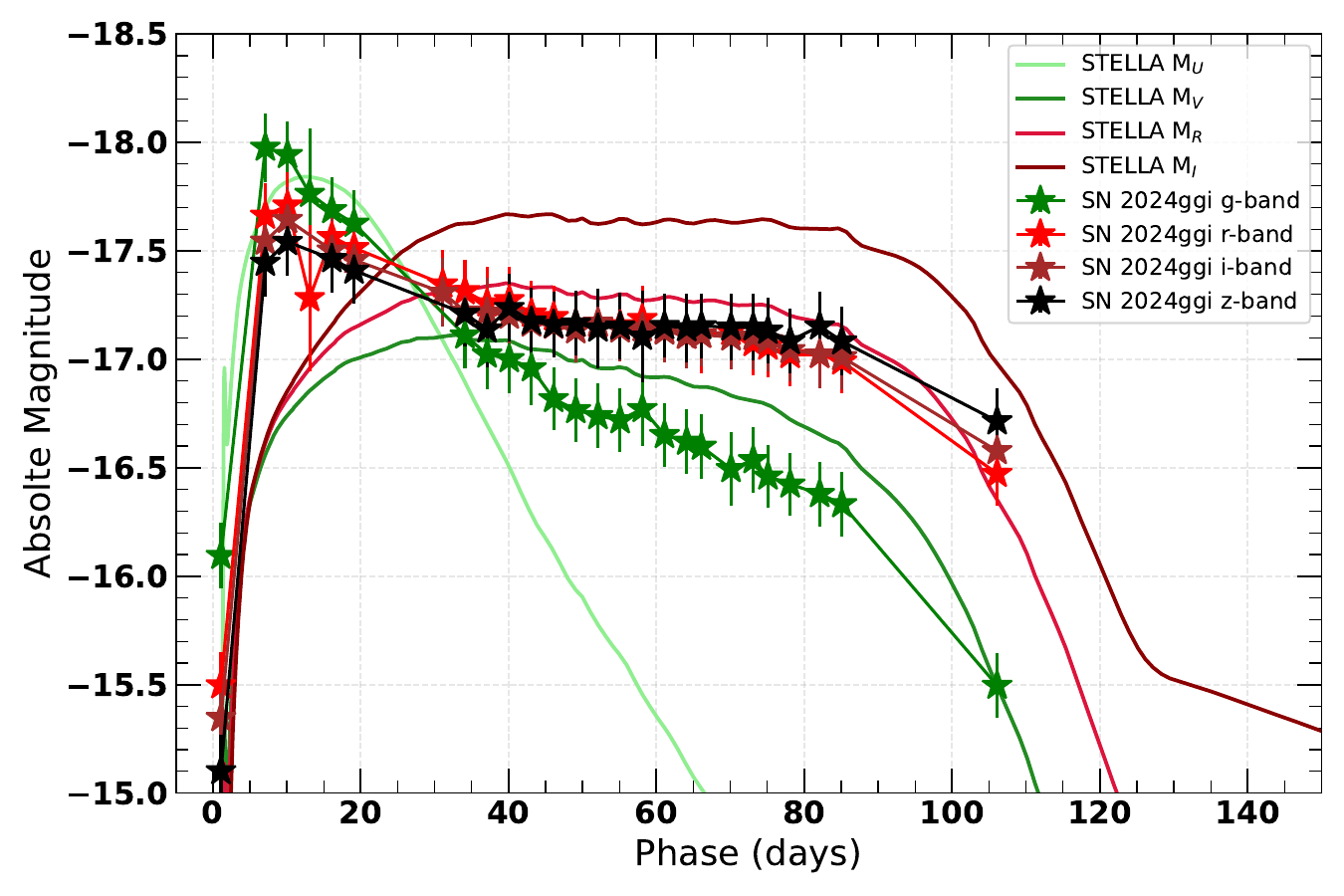}
    \caption{The comparison of {\tt STELLA}-generated synthetic light curves with the observed light curve from \citet[][]{2025A&A...699A..60E}.}
    \label{fig:lightcurve}
\end{figure}

\section{The Multi-band Light Curve Comparison}
The previous section provided details on the key physical characteristics of the favoured model across the various evolutionary stages. After the model arrives at the onset of the core collapse stage, it is separately evolved further to reach the near shock breakout (SBO) stage. To achieve this, the simulation begins by excising the innermost region of the progenitor where the entropy per baryon reaches 4\,k$_{\rm B}$. This removed region represents the material expected to collapse into the proto-neutron star. The stellar model is then evolved further, allowing the infalling material to reach an inner boundary (IB) positioned near the stalled shock. During the subsequent evolution, fallback is incorporated by removing material with negative radial velocity that crosses the IB after the initial few seconds. The supernova explosion is initiated by depositing energy over a period of 0.2\,s into a narrow shell of approximately 0.2\,M$_{\odot}$ adjacent to the IB. The energy injection rate is chosen such that the total energy of the ejecta reaches the prescribed explosion energy (E$_{\rm exp}$). For the model in consideration, the preferred value was E$_{\rm exp}$ = 0.7$\times$10$^{51}$\,erg. The amount of radioactive nickel synthesised during the explosion (M$_{\rm Ni}$ = 0.049\,M$_{\odot}$), is also specified as an input parameter.  For a comprehensive overview of the simulation from the onset of core collapse to the near-SBO stage, one can refer to Section 6.1 of \citet[][]{2018ApJS..234...34P}. The values of various {\tt MESA} simulation parameters also take in to account the results from our earlier stellar evolutionary models presented in \citet[][]{2025ApJ...994..266A,2025RMxAC..59..145A, 2024ApJ...971..163R,2024BSRSL..93..700A, 2023MNRAS.521L..17A, 2022MNRAS.517.1750A, 2022JApA...43...87A, 2022JApA...43....2A, 2021MNRAS.507.1229P, 2021MNRAS.505.2530A, 2021RMxAC..53..215A}.

There were several evidences of the progenitor of SN~2024ggi surrounded by a dense-CSM. Thus, at the near-SBO stage, the favoured model contains an amount of $\sim$0.7\,M$_{\odot}$ of $\beta$-wind \citep[][]{2018MNRAS.476.2840M} CSM attached to it, extended up to $\sim$1600\,R$_{\odot}$.  At the near-SBO stage, {\tt MESA} generates two output files, namely {\tt mesa.hyd} and {\tt mesa.abn}, which contain the information about the structure and the information about the composition, respectively. Utilising these two files as the starting point, {\tt STELLA} \citep[][]{1998ApJ...496..454B,2000ApJ...532.1132B,2004Ap&SS.290...13B,2006A&A...453..229B} solves the radiative transfer equations to compute light curves and velocity evolution. As presented in \citet[][]{2025ApJ...994..266A}, an explosion with E$_{\rm exp}$ = 0.7$\times$10$^{51}$\,erg and M$_{\rm Ni}$ = 0.049\,M$_{\odot}$ could satisfactorily explain the overall bolometric light curve and velocity evolution of SN~2024ggi well. Both, a constant density and an accelerated wind CSM scenarios were explored; however, the mass-loss rate of 1$\times10^{-2}$\,M$_{\odot}$\,yr$^{-1}$ for the case of accelerated-wind CSM falls within the range confined by early phase spectroscopy. The inclusion of CSM could account for the early luminosity excess, which was otherwise under-estimated by {\tt STELLA}-simulated light curve. Figure~\ref{fig:lightcurve} shows the {\tt STELLA}-generated U, V, R, and I-band light curves with the g, r, i, and z-band light curves of SN~2024ggi. The multi-band light curves show satisfactory agreement. The observed light curves were adapted from \citet[][]{2025A&A...699A..60E}.

\section{Results and Discussion}

This proceeding presented the detailed stellar evolutionary dynamics focusing on the favoured 11\,M$_{\odot}$ ZAMS progenitor model for SN~2024ggi, including the explicit representation of the model’s fundamental physical properties across key evolutionary epochs, tracing how parameters such as the surface rotation,  mass-loss rates, and ongoing internal processes evolve prior to the core collapse. In particular, the trajectory of the core-density versus core-temperature ($\rho_{\rm core}$ vs T$_{\rm core}$) track clearly illustrates the successive nuclear burning phases; from pre-main-sequence to helium exhaustion to late-stage carbon depletion and silicon burning, demonstrating a consistent progression with standard massive star evolution theories. 

Alongside these macroscopic trends, the internal structure and mixing processes active within the model were examined, including detailed chemical composition profiles at distinct structural layers and evolutionary stages. The resulting abundance profiles, marked by hydrogen depletion in the central core, helium enrichment in the surrounding shell, and the syntheses of heavier elements in the deep interior, align seamlessly with the expected nucleosynthetic yields of a successful red supergiant progenitor. These chemical and structural characteristics confirm that the modelled 11\,M$_{\odot}$ star possesses the necessary conditions to serve as the possible progenitor system for SN~2024ggi. 

Further, its post-explosion synthetic optical light curves were generated using the hydrodynamic radiation transport simulations. The resulting simulated multiband light curves were compared directly against the observed photometry of SN 2024ggi. The model showed satisfactory agreement, successfully reproducing both the observed early excess due to CSM and the plateau duration driven by the hydrogen recombination in the envelope. Ultimately, this satisfactory alignment between the synthetic light curves and observed photometric data highlights the robustness of the adopted initial parameters. Such detailed theoretical modelling, paired with observational data, provides a powerful tool for testing and refining our fundamental understanding of massive-star evolution and CCSN physics.

\section*{Acknowledgment}
AA acknowledges the financial support from the Yushan Fellow Program by the Ministry of Education, Taiwan (MOE-111-YSFMS-0008-001-P1) and the National Science and Technology Council, Taiwan (NSTC grant 114-2112-M-008-021-MY3).

\end{document}